\documentclass[pdflatex,sn-mathphys-ay]{sn-jnl}

\usepackage{graphicx}%
\usepackage{multirow}%
\usepackage{amsmath,amssymb,amsfonts}%
\usepackage{amsthm}%
\usepackage{mathrsfs}%
\usepackage[title]{appendix}%
\usepackage{xcolor}%
\usepackage{textcomp}%
\usepackage{manyfoot}%
\usepackage{booktabs}%
\usepackage{algorithm}%
\usepackage{algorithmicx}%
\usepackage{algpseudocode}%
\usepackage{listings}%
\usepackage{placeins}

\theoremstyle{thmstyleone}%
\theoremstyle{thmstyletwo}%

\theoremstyle{thmstylethree}%

\begin{document}

\title[Forecasting Methods for Multivariate Time Series]{A Scenario-Based Comparative Analysis of Forecasting Methods for Multivariate Time Series}

\author*[1]{\fnm{Matteo} \sur{Vezzoli}}\email{matteo.vezzoli3@studio.unibo.it}

\author[1]{\fnm{Matteo} \sur{Farn\`e}}

\affil[1]{\orgdiv{Department of Statistical Sciences}, \orgname{University of Bologna}, \orgaddress{\city{Bologna}, \country{Italy}}}

\abstract{
This study presents a comprehensive comparison of econometric, machine learning and deep learning models for multivariate time series forecasting. A unified evaluation framework is developed, combining five controlled simulation scenarios, including stationary dynamics, seasonal components, outlier contamination, higher-order dependence and heteroskedastic volatility, with an empirical application to seven monthly Italian macroeconomic indicators.

The benchmark Vector Autoregression (VAR) is compared with ensemble tree methods (Bagging, Random Forest, XGBoost, LightGBM, CatBoost), Support Vector Regression with linear, polynomial and radial kernels, and Long Short-Term Memory (LSTM) networks. Forecast accuracy is assessed using the Mean Squared Error (MSE) and the Symmetric Mean Absolute Percentage Error (SMAPE).

The results reveal a consistent hierarchy across environments. VAR performs strongly in linear and stationary settings, while boosting methods and Support Vector Regression show competitive performance in series dominated by sharp fluctuations or irregular behaviour. LSTM networks achieve the highest accuracy in scenarios characterised by nonlinear patterns, persistent cycles and time-varying volatility. In the empirical application, the LSTM provides the most accurate forecasts for the Business Production Balance, Composite Leading Indicator and Order Books series, successfully capturing both the COVID-19 contraction and the subsequent rebound.

Overall, the study offers a structured framework for contrasting classical and modern forecasting tools and highlights the contexts in which deep recurrent architectures offer substantial advantages over econometric and machine learning benchmarks.
}


\maketitle

\section{Introduction}\label{sec1}

Forecasting multivariate time series is a central task in economics, finance and other empirical disciplines. Policy evaluation, risk assessment and investment decisions critically depend on the ability to anticipate the joint evolution of interdependent variables such as inflation, industrial production, exchange rates and financial returns. The increasing availability of high-frequency and high-dimensional datasets has strengthened the need for forecasting models capable of capturing cross-variable interactions, nonlinear relationships, structural breaks, seasonal components and time-varying volatility while remaining computationally tractable and interpretable.

Classical econometric models provide the foundational tools in this context. Vector Autoregressive (VAR) models, originally introduced by \citet{Sims1980}, remain the workhorse for multivariate forecasting due to their tractable structure, interpretability and well-established theoretical properties, and are commonly presented in standard econometric references such as \citet{zivot2003}. VAR-based methods have been widely applied in macroeconomic analysis and monetary policy evaluation, while extensions designed to model conditional heteroskedasticity such as ARCH and GARCH processes were first proposed by \citet{engle1982} and \citet{bollerslev1986} and continue to play a central role in financial volatility modelling \citep{francq2019}. However, the linear structure of these models may be restrictive when economic relationships display threshold effects, asymmetric adjustments or nonlinear dynamic patterns. Moreover, unless explicitly generalised, VAR models assume homoskedastic innovations, limiting their ability to accommodate volatility clustering; one of the most distinctive features of financial data.

Motivated by the increasing complexity of modern datasets, recent years have witnessed a rapid expansion in the use of machine learning techniques for forecasting economic and financial time series. 
Tree-based ensemble methods such as Bagging, originally introduced by \citet{Breiman1996} and widely applied in forecasting contexts \citep{Jin2013}, and Random Forests, first proposed by \citet{Breiman2001} and more recently employed in forecasting applications \citep{Marzak2025}, have become standard tools in predictive modelling. Modern gradient boosting algorithms, including XGBoost \citep{Chen2016}, LightGBM \citep{Ke2017} and CatBoost \citep{Dorogush2018}, have similarly gained prominence for their ability to model nonlinear interactions, handle noisy and high-dimensional predictors, and adapt flexibly to heterogeneous data structures.
Empirical studies document strong performance of boosting methods in financial time series forecasting, particularly for stock market dynamics and related indicators \citep{Hartanto2023, Barysheva2023, Wang2023}. This perspective is closely aligned with the broader machine learning framework for time series forecasting discussed in \citet{bontempi2013}.

Support Vector Regression (SVR), developed within the statistical learning framework of \citet{Vapnik1995}, is widely employed in nonlinear time series forecasting and documented extensively in recent survey studies \citep{Sapankevych2009}. Through kernel-based feature transformations and margin-based regularisation, SVR provides a flexible yet controlled approach to nonlinear forecasting, making it particularly effective in environments characterised by moderate nonlinearity, limited sample size or the presence of outliers. Applications include exchange rate prediction, inflation forecasting and financial volatility modelling.

Deep learning methods and in particular recurrent architectures such as Long Short-Term Memory (LSTM) networks, originally proposed by \citet{Hochreiter1997}, have recently emerged as state-of-the-art tools for capturing long-range dependencies and regime changes in time series \citep{Lim2021, Islam2022}. Their gated memory structure enables the learning of long-horizon temporal patterns, nonlinear relationships and time-varying volatility \citep{Feng2017}. A comprehensive review by \citet{hewamalage2021} highlights the strong capacity of recurrent neural networks to model nonlinearities, persistent cycles and forms of stochastic volatility. Applications to macroeconomic and financial forecasting have expanded rapidly \citep{Kader2022, Hua2019}, although their effectiveness depends heavily on data availability, hyperparameter tuning and computational resources, and their interpretability remains more limited than that of classical econometric models.

Despite these advances, recent comparative studies emphasise that no single approach dominates in all environments, with performance varying according to the underlying data-generating process \citep{Gu2020}. This finding is consistent with large-scale empirical analyses showing substantial heterogeneity in the relative performance of machine learning models across forecasting tasks \citep{ahmed2010}. Linear models tend to perform best when the data-generating mechanism is stable and well-specified; machine learning methods excel when nonlinearities, irregularities or heteroskedastic fluctuations dominate; and deep learning architectures achieve strong performance in the presence of long-range temporal dependence but often require large datasets and careful regularisation. This heterogeneity underscores the importance of systematic comparisons evaluating forecasting models under both controlled scenarios and real-world conditions.

This study contributes to this growing literature by providing a comprehensive comparative evaluation of econometric, machine learning and deep learning models for multivariate forecasting. The benchmark specification is the Vector Autoregression (VAR), against which we compare: (i) traditional ensemble methods such as Bagging and Random Forests; (ii) modern gradient boosting algorithms including XGBoost, LightGBM and CatBoost; (iii) Support Vector Regression with linear, polynomial and radial kernels; and (iv) Long Short-Term Memory networks. The evaluation is conducted across five simulation settings designed to reflect key characteristics of economic and financial time series including stationarity, deterministic seasonality, outlier contamination, higher-order dependence and heteroskedastic volatility, and through an empirical application to seven Italian macroeconomic indicators obtained from the OECD.

Forecast accuracy is assessed using the Mean Squared Error (MSE) and the Symmetric Mean Absolute Percentage Error (SMAPE), which jointly capture absolute and scale-free predictive performance \citep{Makridakis1993}. By analysing a diverse set of models under systematically varied environments, the study provides practical guidance for selecting forecasting techniques suited to the statistical properties of the underlying data.

Overall this work bridges econometric and machine learning perspectives and highlights how their integration can enhance predictive accuracy in multivariate forecasting. The findings emphasise the importance of aligning model complexity with the data-generating process and offer new insights into the comparative strengths of traditional and modern forecasting tools.

\section{Forecasting Models}\label{sec2}

This section presents the forecasting models considered in the study. The set spans classical econometric methods, tree-based ensembles, kernel regressors and deep learning architectures, ensuring coverage of both linear and nonlinear dynamic structures.

\subsection{Vector Autoregressive (VAR) Model}

Vector Autoregressive (VAR) models, introduced by \citet{Sims1980}, constitute the standard linear framework for multivariate time series forecasting. A VAR($p$) for the $K$-dimensional vector $\mathbf{y}_t = (y_{1t},\dots,y_{Kt})^\top$ is defined as:
\begin{equation}
\mathbf{y}_t 
= \mathbf{c} + A_1\mathbf{y}_{t-1} + \dots + A_p\mathbf{y}_{t-p} + \boldsymbol{\varepsilon}_t,
\end{equation}
where $\mathbf{c}$ is a vector of intercepts, $A_i$ are $K\times K$ autoregressive coefficient matrices, and $\boldsymbol{\varepsilon}_t$ is a zero-mean innovation term with covariance matrix $\Sigma_\varepsilon$.

Estimation is performed equation-by-equation using Ordinary Least Squares (OLS), exploiting the fact that all equations share the same set of regressors. The lag order $p$ is selected through standard information criteria (AIC or BIC), focusing on improving out-of-sample forecast performance. Recursive forecasts are generated as:
\begin{equation}
\hat{\mathbf{y}}_{T+h}
= \hat{\mathbf{c}} + \sum_{i=1}^p \hat{A}_i \hat{\mathbf{y}}_{T+h-i}, \qquad h \ge 1.
\end{equation}

In this study, the VAR model plays a dual role. First, it acts as the linear benchmark against which machine learning and deep learning techniques are evaluated. Second, VAR processes are used as data-generating mechanisms in the simulation study, enabling controlled experiments on stationarity, persistence, and higher-order dependence.

\subsection{Bagging and Random Forests}

Tree-based ensembles provide a flexible nonparametric alternative for modelling nonlinear dependencies. We consider Bootstrap Aggregating (Bagging) \citep{Breiman1996} and Random Forests \citep{Breiman2001}, two widely used ensemble learning techniques.

Bagging constructs $B$ bootstrap samples from the training data and fits a fully grown regression tree to each sample. Predictions are obtained by averaging across the ensemble:
\begin{equation}
\hat{f}(x) = \frac{1}{B}\sum_{b=1}^B \hat{f}^{(b)}(x),
\end{equation}
which substantially reduces the high variance typical of single-tree models.

Random Forests introduce an additional source of randomness during training. At each tree split, only a random subset of predictors of size $m < p$ is considered for splitting, effectively decorrelating the individual trees and improving variance reduction relative to Bagging. Forecasts are still obtained via simple averaging.

A known limitation of Random Forests is that they do not natively support multivariate outputs, requiring a separate model for each time series. Cross-variable dependencies are incorporated indirectly through lagged predictors from all variables.

In the time series setting, both methods are implemented recursively: lagged values of all series are used as predictors, and multi-step forecasts are produced by iteratively feeding past predictions as inputs. Hyperparameters such as the number of trees, maximum depth, and number of candidate splitting variables ($m$) are tuned through cross-validation.

Although Random Forests improve upon single trees by capturing nonlinear lag interactions, they do not extrapolate trends well, and each target variable requires a separate model. Nonetheless, their robustness and ability to capture complex nonlinear patterns make them a valuable benchmark in the comparative analysis.

\subsection{Boosting Methods}

Boosting represents a second major class of ensemble models, originally formalised in the gradient boosting framework by \citet{Friedman2001}, and designed to improve predictive accuracy by sequentially combining multiple weak learners. Unlike Bagging and Random Forests, which build trees independently, Boosting constructs trees in an iterative manner, where each new learner focuses on the residuals left unexplained by the current ensemble. This sequential mechanism allows the model to capture nonlinearities and higher order interactions that parallel ensembles may overlook.

Three gradient boosting algorithms are considered in this study: XGBoost, LightGBM and CatBoost. Although they share the same gradient-based foundation, they differ in regularization, tree growth strategy and computational design.

\subsubsection{XGBoost}

XGBoost \citep{Chen2016} optimizes a regularized objective function that balances model fit and complexity, which helps control overfitting. Trees are grown in a level-wise fashion, expanding all leaves at a given depth before moving to the next. At iteration $b$, a new tree $h_b(x)$ is fitted to the pseudo residuals:
\begin{equation}
f^{(b)}(x) = f^{(b-1)}(x) + \eta h_b(x),
\end{equation}
where $\eta$ is the learning rate. $L_1$ and $L_2$ penalties on leaf weights, together with constraints on minimum split gain, contribute to model stability and generalization.

\subsubsection{LightGBM}

LightGBM \citep{Ke2017} adopts a leaf-wise growth strategy that expands the leaf achieving the largest loss reduction, rather than growing trees level by level. This strategy accelerates convergence and generally improves accuracy per iteration, although it may require stronger regularization in small samples. Two additional components enhance computational efficiency: Gradient-based One-Side Sampling (GOSS), which prioritizes the most informative observations, and Exclusive Feature Bundling (EFB), which reduces effective dimensionality by grouping mutually exclusive features.

\subsubsection{CatBoost}

CatBoost \citep{Dorogush2018} introduces ordered boosting and symmetric trees to address target leakage and reduce prediction shift. Ordered boosting computes residuals on permuted subsets of the data, avoiding the use of future information, while symmetric tree structures apply identical splits at each depth, producing balanced and computationally efficient trees. Although originally designed for handling categorical predictors, CatBoost also performs well on continuous data due to its stable optimization procedure and built-in regularization mechanisms.

All boosting algorithms are integrated into the same recursive forecasting framework used for the other models. One limitation of boosting in recursive forecasting is that long-range temporal dependencies are not explicitly preserved, so error propagation may accumulate substantially at longer horizons.

\subsection{Support Vector Regression (SVR)}

Support Vector Regression (SVR) extends the Support Vector Machine framework to continuous outcomes, originally introduced by \citet{Vapnik1995}, and further developed in technical expositions such as \citet{Smola2004}. The method estimates a regression function that remains within an $\varepsilon$ deviation from the observed values while controlling model complexity through margin-based regularization. This yields a smooth nonlinear function that is robust to noise and moderate outliers.

Given training data $\{(x_i,y_i)\}_{i=1}^n$, SVR solves a regularized optimization problem whose solution takes the form:
\begin{equation}
f(x) = \sum_{i=1}^{S} \alpha_i K(x_i, x) + b,
\end{equation}
where $K(\cdot,\cdot)$ is a kernel function and the sum is taken over support vectors only. Three kernels are considered: linear, polynomial, and radial basis function (RBF), allowing for increasing degrees of nonlinearity.

SVR is implemented within the same recursive forecasting framework used for tree-based methods. Lagged values and cross lags serve as predictors, while hyperparameters such as the cost parameter $C$, the tolerance $\varepsilon$, and kernel-specific parameters are selected through grid search based on validation MSE. In this study, SVR provides an intermediate level of flexibility between linear VAR models and deep learning approaches.

\subsection{Long Short-Term Memory (LSTM) Networks}

Long Short-Term Memory (LSTM) networks, originally introduced by \citet{Hochreiter1997}, represent the deep learning benchmark considered in this study. They extend standard Recurrent Neural Networks by introducing gated memory cells that regulate the flow of information over time, enabling the model to capture both short- and long-range temporal dependencies. At each time step $t$, the LSTM updates its internal state according to
\begin{equation}
c_t = f_t \odot c_{t-1} + i_t \odot \tilde{c}_t, \qquad 
h_t = o_t \odot \tanh(c_t),
\end{equation}
where $c_t$ is the cell state, $h_t$ the hidden state, and $f_t$, $i_t$, and $o_t$ denote the forget, input and output gates. This architecture mitigates the vanishing gradient problem that affects conventional RNNs and allows the model to adapt to nonlinear and time-varying structures.

In this analysis, LSTMs are trained on lagged and standardized values of all variables. 
While econometric and machine learning models generate multi-step forecasts using a recursive strategy, 
LSTM forecasts are produced using a direct multi-output approach, exploiting the network’s internal 
representation of temporal dependencies. Training relies on the Adam optimizer \citep{Kingma2015} 
with Mean Squared Error as the loss function, with hyperparameters selected via a validation procedure 
to improve generalization.

Hyperparameters such as the number of units, number of layers, dropout rate and batch size are selected through grid search based on validation MSE. 

LSTMs offer the greatest modelling flexibility among the approaches considered, as they can approximate nonlinear dynamics, cross-variable interactions and forms of stochastic volatility without explicit specification. Their empirical performance is strong in complex environments, whereas their advantage diminishes when the data generating mechanism is linear and stationary.

\section{Simulation Study}\label{sec3}

\subsection{Design of the Simulation Experiments}

The simulation analysis is designed to compare the forecasting performance of econometric and machine learning models under controlled yet heterogeneous conditions that reproduce typical features of economic time series. The objective is to assess how alternative approaches behave when persistence, seasonality, structural irregularities, or time-varying volatility are introduced within a coherent experimental framework.

All simulated data are generated from a VAR process, which provides a flexible benchmark capable of replicating realistic temporal and cross variable dependencies. Formally, the process is defined as:
\begin{equation}
\mathbf{y}_t = A_1 \mathbf{y}_{t-1} + A_2 \mathbf{y}_{t-2} + \dots + A_p \mathbf{y}_{t-p} + \boldsymbol{\varepsilon}_t, \qquad \boldsymbol{\varepsilon}_t \sim \mathcal{N}(\mathbf{0}, \Sigma),
\end{equation}
where $\mathbf{y}_t = (y_{1t}, \dots, y_{Kt})^\top$ denotes the vector of endogenous variables, $A_i \in \mathbb{R}^{K \times K}$ are autoregressive coefficient matrices, and $\Sigma$ is the positive definite covariance matrix of the innovations. 
The baseline structure consists of a bivariate system ($K = 2$) with innovations drawn from a multivariate normal distribution with correlated components, allowing for contemporaneous cross dependence. All simulated VAR processes are generated under strict covariance stationarity by retaining only parameter draws whose companion matrix has all eigenvalues inside the unit circle, while in the heteroskedastic scenario GARCH(1,1) innovations are imposed to satisfy $\alpha+\beta<1$, ensuring finite unconditional variance and a well-defined volatility process.
Each scenario modifies the baseline VAR specification to introduce a specific feature, such as deterministic seasonality, additive outliers, higher order dynamics, or heteroskedastic innovations, while maintaining a coherent dependence structure across settings. In this way, any variation in forecast accuracy reflects the change in data properties rather than differences in dimension or estimation strategy.

To obtain reliable average performance measures, each configuration is replicated 100 times using independent random seeds, with each replication consisting of $n = 500$ observations.
The sample is split into a training set and a test set, and all models are evaluated through a recursive one step ahead forecasting procedure, where predictions are produced sequentially along the test sample using only past data. Model accuracy is assessed through two complementary performance measures, the Mean Squared Error and the Symmetric Mean Absolute Percentage Error, which jointly capture both absolute and scale free forecast precision.
Average results and standard deviations across replications are reported to ensure robust inference on model performance.

\subsection{Hyperparameter Tuning and Model Training}

Hyperparameter tuning is carried out through a consistent two stage procedure for all forecasting methods. First, a grid of candidate parameter combinations is evaluated on a validation set using recursive one step ahead forecasting, and the Mean Squared Error (MSE) over the entire prediction horizon is used as selection criterion. Once the optimal configuration is identified, each model is refitted on the full training sample and used to generate the final forecasts. This approach ensures comparability across methods and prevents tuning induced overfitting.
To avoid any form of data leakage, all hyperparameter selection is carried out exclusively on the validation subset preceding the evaluation window, ensuring that no information from the test sample was used during model calibration.

For tree based ensembles, the tuning process involves the parameters governing model complexity and regularization. In the case of Bagging and Random Forests, selection focuses on the number of trees, the maximum depth, and the number of predictors considered at each split. Boosting methods, including XGBoost, LightGBM, and CatBoost, require calibration of the learning rate, maximum tree depth, number of boosting rounds, and regularization terms such as minimum child weight or L2 regularization.
Learning rates between 0.01 and 0.1, depths between 3 and 9, and up to two hundred boosting iterations are considered, reflecting typical trade offs between flexibility and generalization. All ensemble models are trained on lagged values of the simulated series in order to maintain a homogeneous input design across algorithms.

Support Vector Regression models are tuned over the regularization parameter $C$, the width of the $\varepsilon$ insensitive loss, and kernel specific parameters. The grids include values of $C$ between 0.5 and 10, $\varepsilon$ between 0.01 and 0.2, polynomial degrees between 2 and 4, and radial basis function scales $\gamma \in \{0.001, 0.01, 0.05, 0.1, 0.3\}$. The optimal specification is selected on the basis of validation MSE and subsequently retrained for final forecasting.

Long Short-Term Memory networks are trained using the Adam optimizer \citep{Kingma2015} with mean squared error as loss function. A structured grid explores the number of hidden units, dropout rates, batch sizes, and learning rates between $10^{-4}$ and $10^{-2}$. The number of epochs ranges between 50 and 100, with early stopping triggered after twenty epochs without improvement. All input features are standardized prior to training to improve numerical stability and convergence. This configuration yields a balanced architecture capable of capturing nonlinear and long range temporal dependencies without excessive parameterization.

\subsection{Simulation Scenarios}

\begin{figure}[H]
    \centering
    \includegraphics[width=\textwidth]{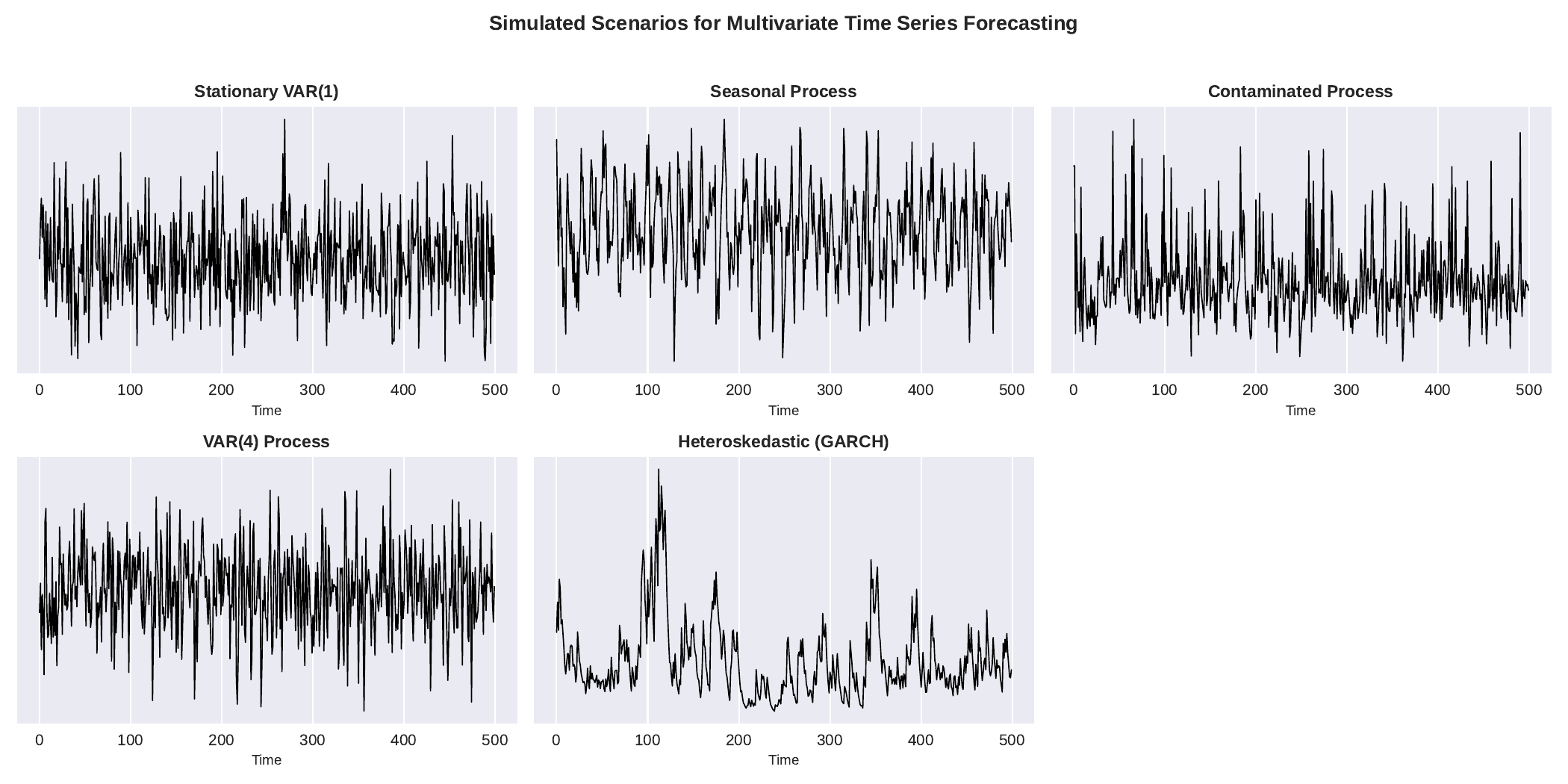}
    \caption{Representative realizations of the simulated scenarios considered in the 
    study. The panels illustrate, respectively, a stationary VAR(1) process, a seasonal 
    process with stochastic sinusoidal components, a contaminated process with additive 
    outliers, a higher-order VAR(4) specification, and a heteroskedastic process 
    generated through GARCH-type stochastic volatility.}
    \label{fig:sim_scenarios}
\end{figure}

To evaluate the robustness of the forecasting methods under different data generating 
environments, several simulation settings are considered. 
Representative realizations of the five simulation settings are displayed in 
Figure~\ref{fig:sim_scenarios}.
All scenarios are based on a 
bivariate Vector Autoregressive process of fixed length, so that differences in forecast 
accuracy can be attributed exclusively to changes in data properties rather than model 
dimension.

These scenarios are selected because they capture key empirical features commonly observed 
in macroeconomic and financial time series, including persistence, deterministic 
seasonality, episodic outliers, higher-order autoregressive structure, and volatility 
clustering.

The benchmark setting is a stationary VAR(1) model with Gaussian innovations. The 
bivariate process follows
\[
\mathbf{y}_t = A_1 \mathbf{y}_{t-1} + \boldsymbol{\varepsilon}_t,
\qquad \boldsymbol{\varepsilon}_t \sim \mathcal{N}(\mathbf{0}, \Sigma),
\]
where the autoregressive matrix and intercepts are generated randomly while ensuring 
covariance stationarity. A single representative realization from this scenario is used 
for hyperparameter tuning to avoid repeated optimisation across replications.

To incorporate cyclical behavior analogous to seasonal dynamics, a stochastic 
sinusoidal component is added to the series. The seasonal VAR(1) process is specified as
\[
\mathbf{y}_t = A_1 \mathbf{y}_{t-1} + \mathbf{s}_t + \boldsymbol{\varepsilon}_t,
\qquad \boldsymbol{\varepsilon}_t \sim \mathcal{N}(\mathbf{0}, \Sigma),
\]
where the seasonal vector $\mathbf{s}_t$ is defined as
\[
\mathbf{s}_t =
\begin{pmatrix}
\sin(2\pi t/12) \\
\cos(2\pi t/12)
\end{pmatrix}
+
\boldsymbol{\eta}_t,
\qquad 
\boldsymbol{\eta}_t \sim \mathcal{N}(\mathbf{0}, \sigma^2 I_2),
\]
and the noise level $\sigma$ varies across simulations. A fixed seasonal realization is 
used for hyperparameter calibration.

A further scenario introduces additive outliers to emulate irregular or anomalous 
observations. Starting from the stationary VAR(1) structure, 15\% of the time points in 
each series are randomly perturbed according to
\[
y_{i,t} \leftarrow y_{i,t} + z_{i,t}, 
\qquad 
z_{i,t} \sim \mathcal{N}(\mu, \sigma^2),
\]
using a representative contaminated series for hyperparameter selection.

To examine the impact of richer autoregressive dynamics, a higher-order VAR(4) process is 
simulated:
\[
\mathbf{y}_t = 
A_1\mathbf{y}_{t-1} + 
A_2\mathbf{y}_{t-2} + 
A_3\mathbf{y}_{t-3} + 
A_4\mathbf{y}_{t-4} 
+ \boldsymbol{\varepsilon}_t,
\qquad 
\boldsymbol{\varepsilon}_t \sim \mathcal{N}(\mathbf{0}, \Sigma),
\]
with coefficient matrices generated under stationarity. A single VAR(4) realization is 
used for tuning.

Finally, heteroskedasticity is introduced through a stochastic volatility structure of 
GARCH(1,1) type. For each series,
\[
\sigma_{i,t}^2 = \omega_i + \alpha_i \varepsilon_{i,t-1}^2 + \beta_i \sigma_{i,t-1}^2,
\qquad \alpha_i + \beta_i < 1,
\]
and the conditional standard deviations $\sigma_{i,t}$ form the forecasting target. A 
single volatility realization is used for hyperparameter optimisation.

Across all scenarios, only one structural feature is altered at a time, ensuring a 
transparent and interpretable framework for comparing econometric, machine learning, and 
deep learning models before moving to the empirical application.

\FloatBarrier

\

\

\subsection{Simulation Results}

The simulations reveal clear differences in forecasting performance across the five environments. The ranking summaries for both MSE (Table~\ref{tab:rank_mse_all_scenarios}) and SMAPE (Table~\ref{tab:rank_smape_all_scenarios}) show highly consistent patterns, indicating that the conclusions do not depend on the choice of evaluation metric.

In the stationary scenario (Scenario 1), the Vector Autoregressive model is the best-performing method according to both MSE (rank 2.16) and SMAPE (2.87). All other models lag at a considerable distance. LSTM achieves mid-range performance (4.05 MSE and 4.30 SMAPE), while Support Vector Regression with a linear kernel ranks similarly (5.07 and 5.57). Tree-based ensembles perform clearly worse, and the SVM radial kernel is the weakest model overall in both metrics. These results confirm that when the data-generating mechanism is linear and well specified, classical econometric models remain the most reliable across accuracy measures.

In the seasonal scenario (Scenario 2), model performance becomes more heterogeneous, but the ranking remains broadly consistent across MSE and SMAPE. VAR retains the top position (2.16 and 3.10), while Support Vector Regression improves substantially relative to Scenario 1, with the linear and polynomial kernels achieving comparable mid-range ranks in both metrics. LSTM adapts reasonably well to periodic patterns, although with higher variability. Boosting methods, including XGBoost, LightGBM, and CatBoost, consistently perform among the worst models under both MSE and SMAPE, indicating difficulty in learning stochastic seasonality regardless of the evaluation criterion.

In the outlier scenario (Scenario 3), robustness becomes central, and the two metrics deliver aligned conclusions. VAR again achieves the best MSE rank (1.72) and remains competitive in SMAPE (3.75). Support Vector Regression exhibits strong robustness across kernels, ranking among the top performers in both metrics, with the linear kernel achieving 4.13 (MSE) and 3.48 (SMAPE). Random Forest and Bagging occupy intermediate positions, while boosting methods deteriorate markedly under contamination in both metrics. LSTM remains reasonably stable, although less robust than the linear approaches in both MSE and SMAPE.

In the higher-order autoregressive scenario (Scenario 4), the two accuracy measures agree in identifying LSTM as the best performer (2.01 MSE and 2.70 SMAPE), closely followed by VAR (2.11 and 2.65). These two models consistently dominate the environment with long-range dependencies. Support Vector Regression performs poorly across both metrics, with ranks between 4.35 and 7.88. Boosting methods do not show meaningful improvement in this setting and remain among the weakest performers, reflecting their sensitivity to noise and their limited ability to exploit long-range linear dependencies. This scenario highlights the advantage of recurrent neural architectures in learning deeper autoregressive structure.

In the heteroskedastic scenario (Scenario 5), the conclusions based on MSE and SMAPE are again perfectly aligned. The GARCH specification, which explicitly models conditional variance, obtains the best results (1.31 MSE and 1.56 SMAPE). LSTM is the only competing method capable of approaching this benchmark (1.69 MSE and 1.44 SMAPE). All other models, including tree-based ensembles, boosting methods, and Support Vector Regression, show substantially inferior performance according to both accuracy measures. This result confirms that recurrent neural networks can partially adapt to volatility clustering even without an explicit variance equation.

Overall, the simulations reveal a stable hierarchy across both MSE and SMAPE. Linear econometric models dominate in environments characterized by stationary or seasonal linear structure. Support Vector Regression and Random Forests offer robust behavior under outlier contamination. Boosting methods do not improve in the higher-order autoregressive setting and continue to rank among the weakest models, largely because they remain sensitive to noise and volatility under both MSE and SMAPE. LSTM networks provide the strongest gains in scenarios with long memory or time-varying volatility, ranking first or second in the most complex settings. 
Additionally, the percentage difference results reported in Appendix Tables~\ref{tab:appendix_mse_percentage} and \ref{tab:appendix_smape_percentage} fully support these conclusions, confirming that the same hierarchy of performance emerges when accuracy is evaluated relative to the benchmark model.

\begin{sidewaystable*}
\centering
\caption{Average and standard deviation of ranks according to MSE across the five simulated scenarios.}
\label{tab:rank_mse_all_scenarios}
\begin{tabular}{lcccccccccc}
\toprule
\textbf{Model} 
& \textbf{Sc1 Avg} & \textbf{Sc1 SD} 
& \textbf{Sc2 Avg} & \textbf{Sc2 SD}
& \textbf{Sc3 Avg} & \textbf{Sc3 SD}
& \textbf{Sc4 Avg} & \textbf{Sc4 SD}
& \textbf{Sc5 Avg} & \textbf{Sc5 SD} \\
\midrule
VAR            & 2.16 & 1.63 & 2.16 & 1.19 & 1.72 & 1.06 & 2.11 & 1.13 & --   & --   \\
GARCH          & --   & --   & --   & --   & --   & --   & --   & --   & 1.31 & 0.46 \\
LSTM           & 4.05 & 2.66 & 4.75 & 3.38 & 4.65 & 3.11 & 2.01 & 1.98 & 1.69 & 0.46 \\
Random Forest  & 6.50 & 1.98 & 4.99 & 1.90 & 4.74 & 2.18 & 4.74 & 1.64 & 5.51 & 1.88 \\
Bagging        & 7.40 & 2.49 & 6.65 & 2.10 & 6.34 & 2.34 & 6.24 & 2.22 & 6.42 & 1.61 \\
XGBoost        & 5.24 & 2.44 & 8.01 & 1.62 & 6.97 & 2.41 & 8.04 & 1.73 & 7.59 & 2.42 \\
LightGBM       & 4.20 & 2.08 & 6.53 & 2.35 & 9.46 & 1.53 & 7.44 & 2.20 & 5.91 & 2.04 \\
CatBoost       & 5.35 & 3.19 & 9.32 & 1.62 & 7.71 & 2.64 & 8.08 & 2.55 & 6.30 & 2.39 \\
SVM Linear     & 5.07 & 2.10 & 3.06 & 1.41 & 4.13 & 1.87 & 4.35 & 1.77 & 8.88 & 1.82 \\
SVM Radial     & 8.89 & 2.01 & 5.74 & 1.99 & 5.44 & 1.90 & 7.88 & 2.05 & 5.96 & 2.06 \\
SVM Polynomial & 6.68 & 2.24 & 3.89 & 1.57 & 5.11 & 2.00 & 5.20 & 2.14 & 5.43 & 1.82 \\
\botrule
\end{tabular}

\centering
\caption{Average and standard deviation of ranks according to SMAPE across the five simulated scenarios.}
\label{tab:rank_smape_all_scenarios}
\begin{tabular}{lcccccccccc}
\toprule
\textbf{Model} 
& \textbf{Sc1 Avg} & \textbf{Sc1 SD} 
& \textbf{Sc2 Avg} & \textbf{Sc2 SD}
& \textbf{Sc3 Avg} & \textbf{Sc3 SD}
& \textbf{Sc4 Avg} & \textbf{Sc4 SD}
& \textbf{Sc5 Avg} & \textbf{Sc5 SD} \\
\midrule
VAR            & 2.87 & 2.30 & 3.10 & 1.83 & 3.75 & 2.64 & 2.65 & 2.06 & --   & --   \\
GARCH          & --   & --   & --   & --   & --   & --   & --   & --   & 1.56 & 0.50 \\
LSTM           & 4.30 & 2.84 & 4.90 & 3.45 & 5.59 & 3.13 & 2.70 & 2.41 & 1.44 & 0.50 \\
Random Forest  & 6.34 & 2.29 & 5.03 & 2.23 & 5.50 & 2.05 & 4.85 & 2.11 & 5.84 & 1.59 \\
Bagging        & 7.44 & 2.29 & 6.55 & 2.08 & 6.68 & 2.44 & 6.31 & 2.45 & 6.46 & 1.71 \\
XGBoost        & 5.17 & 2.57 & 7.73 & 2.02 & 6.90 & 2.43 & 7.67 & 2.26 & 8.05 & 2.07 \\
LightGBM       & 4.50 & 2.14 & 5.96 & 3.08 & 8.98 & 1.97 & 7.40 & 2.50 & 6.16 & 2.01 \\
CatBoost       & 5.26 & 3.29 & 8.95 & 2.24 & 7.33 & 2.80 & 7.38 & 3.04 & 6.87 & 2.36 \\
SVM Linear     & 5.57 & 2.66 & 3.66 & 1.84 & 3.48 & 2.68 & 4.85 & 2.06 & 8.59 & 2.02 \\
SVM Radial     & 8.51 & 2.36 & 5.71 & 2.29 & 4.60 & 2.25 & 7.44 & 2.42 & 4.98 & 1.99 \\
SVM Polynomial & 6.47 & 2.29 & 4.29 & 2.44 & 4.21 & 2.07 & 5.29 & 2.18 & 5.05 & 1.74 \\
\botrule
\end{tabular}
\end{sidewaystable*}

\FloatBarrier

\section{Empirical Application to Italian Macroeconomic Indicators}\label{sec:empirical}

This section presents an empirical evaluation of the forecasting models using a set of monthly macroeconomic indicators for Italy. In contrast with the controlled simulation study, real-world time series display trends, cyclical movements, structural breaks, nonlinear dynamics and episodes of heightened volatility. These features make the empirical setting the most challenging environment for analysis and provide a rigorous test of the relative forecasting performance of competing models.

\subsection{Data Description and Preprocessing}

The dataset consists of seven monthly macroeconomic indicators obtained from the OECD and accessed through the \citet{fred2024} database. The variables include the Consumer Price Index (CPI), the Composite Leading Indicator (CLI), Imports (seasonally adjusted, in USD millions), the Business Production Balance, the Order Books Balance, the Orders Index, and the Consumer Confidence Indicator. The sample spans January~1973 to December~2023 (612 observations) and covers multiple business cycles, periods of stagnation, inflationary pressures, and extraordinary disruptions such as the COVID--19 shock.

\begin{figure}[ht]
\centering
\includegraphics[width=0.8\textwidth]{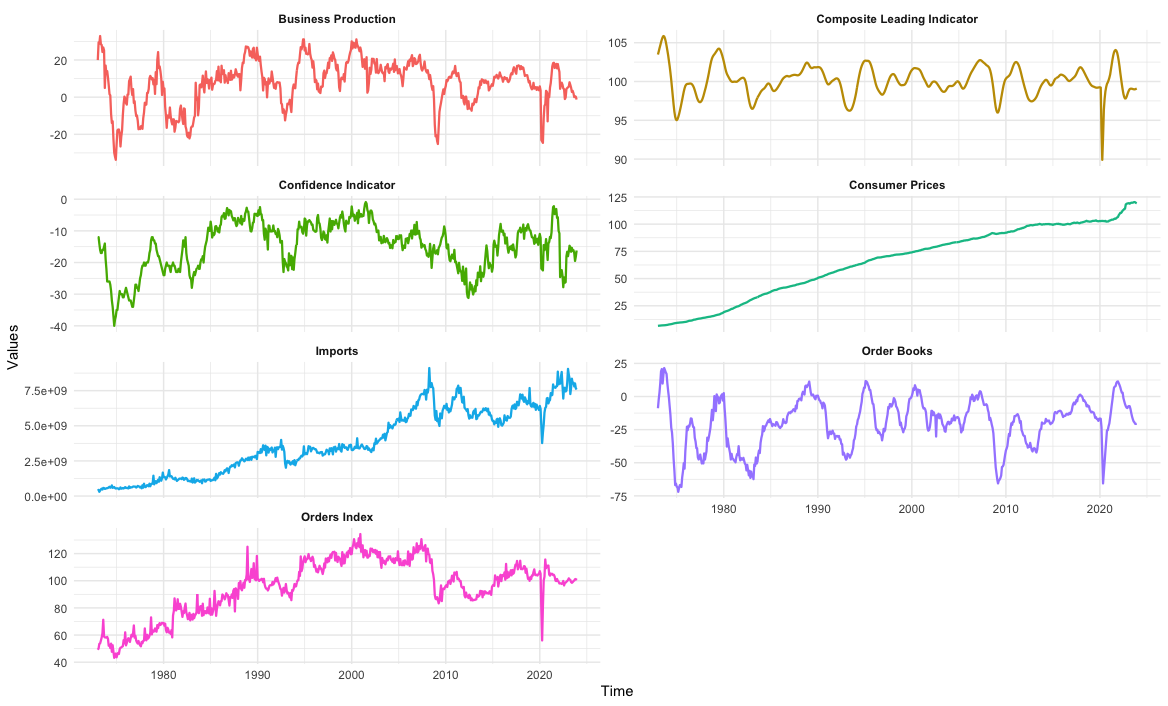}
\caption{Time series plots of the seven Italian macroeconomic indicators used in the empirical analysis, spanning January~1973 to December~2023. The series display substantial heterogeneity in terms of trend behaviour, cyclical components, volatility, and structural breaks.}
\label{fig:raw_series}
\end{figure}

Figure~\ref{fig:raw_series} displays the raw time series. The indicators exhibit substantial heterogeneity in their dynamics. CPI and Imports follow pronounced upward trends, whereas CLI, Business Production, and Order Books display cyclical movements around relatively stable means. Consumer Confidence and the Orders Index show irregular fluctuations and time-varying volatility. This diversity highlights the need for careful preprocessing and motivates a comparison of forecasting methods with different levels of flexibility.

\FloatBarrier

Statistical properties differ markedly across the indicators. Augmented Dickey--Fuller tests suggest stationarity for CLI, Business Production, and Order Books, whereas CPI, Imports, Consumer Confidence, and the Orders Index exhibit unit-root behaviour. To ensure comparability across models, CPI, Consumer Confidence, and the Orders Index are first-differenced, while Imports are log-transformed and differenced. All models except LSTM are estimated on stationary but non-standardized representations. LSTM networks rely on standardized inputs, as is common in deep learning. For the VAR model, the lag order is selected using the Akaike Information Criterion (AIC) over a maximum of twelve monthly lags, which leads to a VAR(4) specification. This choice is consistent with the short-run dynamics typically observed in monthly macroeconomic indicators and with the simulation results, where the AIC-selected VAR systematically outperformed the BIC-based alternative despite exhibiting nearly identical forecast errors.

Table~\ref{tab:descriptive_stats} reports the descriptive statistics of the stationary-transformed indicators over the training sample (1973--2018), including first differences or log-differences where required.

\begin{table}[ht]
\centering
\caption{Descriptive statistics of the stationary-transformed Italian macroeconomic indicators (training sample, 1973--2018).}
\label{tab:descriptive_stats}
\begin{tabular}{lcccc}
\toprule
\textbf{Series} & \textbf{Mean} & \textbf{SD} & \textbf{Min} & \textbf{Max} \\
\midrule
Order Books & -20.5043 & 18.6510 & -71.9500 & 21.4900 \\
Business Production & 8.0356 & 12.3330 & -33.7200 & 32.8800 \\
Confidence Indicator & 0.0040 & 1.8947 & -7.5000 & 7.6000 \\
Orders Index & 0.0922 & 4.5765 & -24.1584 & 20.2308 \\
Consumer Prices & 0.1737 & 0.1562 & -0.5000 & 0.5900 \\
Imports & 0.0055 & 0.0948 & -0.5531 & 0.5041 \\
Composite Leading Indicator & 100.1421 & 1.8363 & 95.0193 & 105.8593 \\
\bottomrule
\end{tabular}
\end{table}

The forecasting design follows a realistic temporal split. All models are trained from January~1973 to December~2018, and the final 60 observations (January~2019 to December~2023) serve as the out-of-sample evaluation period. This interval includes the COVID--19 contraction, the subsequent rebound, and the inflation surge of 2021--2023. These abrupt shifts, combined with persistent nonlinearities and recurrent cyclical patterns, make the empirical forecasting task particularly challenging.

\

\

\

\

\

\
\

\

\subsection{Forecasting Results}

To provide a concise summary of the empirical comparison, the forecast accuracy for the seven indicators is synthesized through average ranks between models according to MSE and SMAPE. The results, reported in Table~\ref{tab:avg_ranks_empirical}, offer a unified view of performance without relying on multiple variable-specific tables and facilitate direct comparison across methods.

\begin{table}[ht]
\centering
\caption{Average ranks across all empirical macroeconomic time series, according to MSE and SMAPE.}
\label{tab:avg_ranks_empirical}
\begin{tabular}{lcc}
\toprule
\textbf{Model} & \textbf{Avg Rank MSE} & \textbf{Avg Rank SMAPE} \\
\midrule
LSTM           & 3.43 & 1.86 \\
LightGBM       & 4.43 & 3.57 \\
XGBoost        & 4.57 & 6.29 \\
VAR            & 4.71 & 6.57 \\
Random Forest  & 5.43 & 8.00 \\
CatBoost       & 6.29 & 6.29 \\
SVM Radial     & 6.14 & 6.71 \\
Bagging        & 6.43 & 5.71 \\
SVM Linear     & 6.43 & 6.86 \\
SVM Polynomial & 7.14 & 5.86 \\
\botrule
\end{tabular}
\end{table}
\FloatBarrier

The ranking results in Table~\ref{tab:avg_ranks_empirical} reveal a clear hierarchy. LSTM is the top-performing model, achieving the lowest MSE and SMAPE. Its ability to accommodate nonlinearities and persistent cyclical behaviour is particularly valuable for the Composite Leading Indicator, Business Production, and Order Books indicator. LightGBM emerges as the strongest traditional machine learning alternative, providing consistent performance across metrics. XGBoost attains similar MSE performance but exhibits weaker SMAPE rankings, which indicates reduced accuracy in capturing percentage-based fluctuations. CatBoost delivers intermediate results.

The VAR model performs better than several nonlinear alternatives, confirming that linear multivariate dependence captures a substantial share of short-run macroeconomic dynamics. Its limitations emerge primarily during abrupt structural shifts, where nonlinear methods adjust more rapidly. Support Vector Regression displays heterogeneous behaviour. The radial kernel consistently outperforms the linear and polynomial versions, although none approaches the reliability of LSTM or LightGBM.

Random Forest and Bagging offer stable but modest accuracy. They perform adequately when the underlying series evolve smoothly, but struggle with abrupt movements and recurrent cycles, reflecting the limitations of tree-based models in representing temporal dependence directly.

\begin{figure}[H]
\centering
\includegraphics[width=0.8\textwidth]{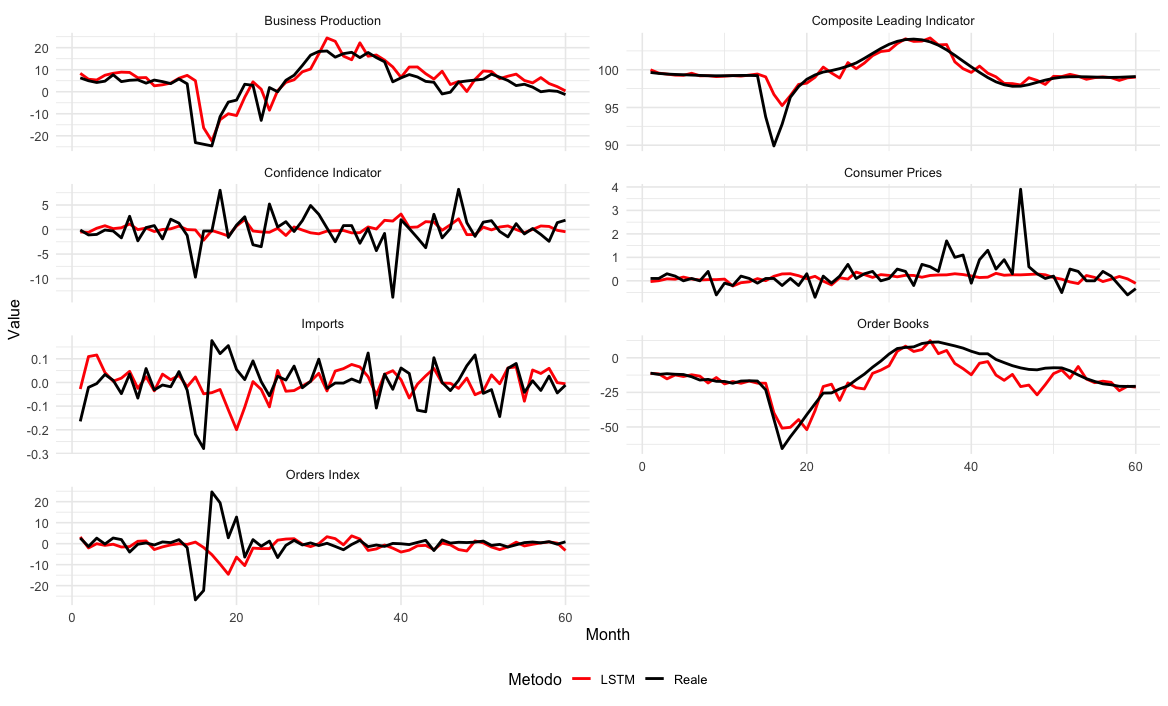}
\caption{Out-of-sample forecasts produced by the LSTM model (red) and realised values (black) for the transformed macroeconomic indicators over the test period January 2019 to December 2023.}
\label{fig:lstm_differenced}
\end{figure}

A visual assessment of the forecasts provides additional insight. Figure~\ref{fig:lstm_differenced} displays the one-step-ahead predictions produced by the LSTM for all indicators in differenced or log-differenced form. Presenting the forecasts on the transformed scale ensures coherence with the estimation framework.

\FloatBarrier

The patterns in Figure~\ref{fig:lstm_differenced} confirm the strong performance of the LSTM across all indicators. The model tracks short-run fluctuations in the Composite Leading Indicator, Business Production, and Order Books with high precision, capturing both the direction and magnitude of individual movements. It responds promptly to the contraction associated with the COVID–19 shock. Despite the absence of comparable episodes in the training data, the LSTM reproduces the sharp declines in Business Production, Composite Leading Indicator, and Order Books with limited delay, in contrast with the gradual adjustments characteristic of linear benchmarks.

Even for the Orders Index and Imports, the two indicators that show the strongest volatility in the post pandemic and inflationary period, the LSTM captures the main directional movements without systematic underreaction.

Taken together, the quantitative evidence in Table~\ref{tab:avg_ranks_empirical} and the forecast patterns in Figure~\ref{fig:lstm_differenced} lead to a consistent conclusion. The LSTM architecture delivers the most accurate and robust forecasts across the diverse set of Italian macroeconomic indicators. LightGBM provides the most reliable traditional machine learning alternative, while VAR remains competitive in environments dominated by linear dependence. Boosting methods and Support Vector Regression produce occasional strong results, but do not match the overall reliability displayed by LSTM.

These patterns have a natural economic interpretation. The Composite Leading Indicator, Business Production and Order Books are inherently cyclical and remain stationary in levels, which makes them particularly suitable for recurrent architectures such as LSTM that can exploit repeated temporal patterns. By contrast, the series that become stationary only after differencing lose part of their persistent structure, which reduces the informational content available to deep recurrent networks and makes linear benchmarks relatively more competitive.
For practitioners, these findings suggest that VAR models remain reliable in stable or trend-dominated environments, whereas LSTM networks offer clear gains when cyclical dynamics or abrupt structural shocks, such as the COVID-19 contraction, dominate the data.

In general, the empirical findings reinforce the conclusions drawn from the simulation study and highlight the advantages of recurrent neural architectures in macroeconomic environments characterised by structural shocks and heterogeneous dynamic patterns.

\section{Discussion and Conclusion}\label{sec:discussion_conclusion}

This section provides a unified interpretation of the simulation and empirical findings, highlighting the mechanisms that drive the observed hierarchy of forecasting performance and summarising their broader implications for applied work. While the previous sections documented the accuracy of each method under both controlled and real-world conditions, the aim here is to clarify why certain approaches dominate in specific environments, and what these patterns reveal about the relationship between model complexity and the statistical properties of the data.

Across the five simulation scenarios and the empirical application to Italian macroeconomic indicators, a consistent structure emerges. Methods grounded in linear dynamics, such as the Vector Autoregressive model, tend to perform best when the data-generating mechanism is stable, stationary, and dominated by short-run dependence. Their strong performance in the stationary and seasonal scenarios, as well as their competitive behaviour in the empirical application, confirms that a substantial portion of multivariate macroeconomic dynamics can be effectively captured through linear structures. However, their rigidity becomes evident in the presence of structural breaks or nonlinear adjustments, where they adapt more slowly than flexible machine learning and deep learning approaches.

In contrast, nonlinear methods display clear advantages when the underlying series exhibit irregular patterns, persistent cycles, or time-varying volatility. Support Vector Regression provides robust performance in environments contaminated by outliers or dominated by moderate nonlinearities, whereas tree-based ensemble models offer stability across scenarios but struggle to represent long-memory behaviour and cyclical structure. Boosting algorithms, including XGBoost, LightGBM, and CatBoost, achieve strong results in some situations but lack the uniform reliability required to outperform simpler models consistently, particularly when volatility clustering or higher-order dependence dominates.

A more distinctive pattern emerges for recurrent neural architectures. LSTM networks exhibit the greatest flexibility among the considered methods, excelling in scenarios characterised by nonlinear dynamics, persistent cycles, and stochastic volatility. Their advantage becomes particularly pronounced when the full temporal structure of the data is preserved. This is evidenced by the empirical application: LSTM networks rank first in three out of the seven indicators, and these correspond precisely to the series that remain stationary in levels and display recurrent cyclical movements. For these indicators, differencing is not required, allowing the model to exploit the complete temporal structure present in the levels. By contrast, for non-stationary variables, differencing removes long-run components and persistent features that could otherwise be leveraged by recurrent architectures. As a consequence, the LSTM extracts richer temporal information from the indicators that are stationary in levels, which contributes to its ability to reproduce both the sharp contraction associated with the COVID--19 shock and the subsequent rebound, despite the absence of comparable events in the training sample.

These empirical patterns closely mirror the behaviour observed in the controlled experiments. In the higher-order autoregressive scenario, where long-range dependence dominates, the LSTM outperforms all alternative models. In the heteroskedastic scenario, it approaches the accuracy of the correctly specified GARCH model, despite not modelling conditional variance explicitly. Across environments, the percentage-difference results reported in the Appendix confirm the same hierarchy: linear models dominate when linear assumptions hold, nonlinear kernel methods remain robust in the presence of irregularities, and recurrent architectures excel when the data display deep persistence or structural change.

From a computational perspective, the models considered in this study differ substantially in training time. Classical VAR models and tree-based ensembles such as Bagging, Random Forests, LightGBM and CatBoost are the fastest to estimate, reflecting their relatively simple optimisation structure. Support Vector Regression and XGBoost require more extensive hyperparameter tuning and are noticeably slower, while LSTM networks exhibit the highest computational cost due to iterative gradient-based training and the sensitivity of their performance to tuning choices. In the empirical and simulated settings examined here, however, the overall computational burden remained modest relative to the scale of the forecasting task.

These results also point to several promising directions for future research. A natural extension is to examine whether the comparative patterns documented here persist in longer samples or in higher-dimensional systems, where cross-variable interactions may play a more substantial role. It would also be valuable to assess model robustness under richer macroeconomic structures, for example by introducing regime-switching dynamics or nonlinear transition mechanisms. Moreover, recent advances in modern deep learning architectures, such as Transformer-based models, offer compelling opportunities for further improving forecasting performance in complex multivariate environments.

Taken together, these findings underline the importance of aligning model complexity with the statistical characteristics of the data. Classical econometric models remain highly effective in settings that conform to their structural assumptions, providing a transparent and stable benchmark against which more flexible approaches can be evaluated. At the same time, machine learning algorithms and deep recurrent architectures offer substantial gains when the underlying dynamics involve nonlinear transitions, long memory, or volatility shifts. Rather than viewing these approaches as substitutes, the evidence suggests a complementary perspective: different models excel under different data-generating regimes, and their combined use can offer valuable diagnostic insight for applied forecasting practice.

\section*{Declarations}

\noindent\textbf{Author contributions}
Matteo Vezzoli: Data curation; Formal analysis; Investigation; Methodology; Software; Visualization; Writing -- original draft.\\
Matteo Farn\`e: Conceptualization; Methodology; Supervision; Validation; Writing -- review and editing.

\noindent\textbf{Funding}
Matteo Farn\`e has been funded by the PRIN project ``Latent variable models and dimensionality reduction methods for complex data'', project code 20224CRB9E, CUP J53C24002550006, of which he is a member for the unit of the University of Bologna.

\noindent\textbf{Competing interests}
The authors have no competing interests to declare that are relevant to the content of this article.

\noindent\textbf{Data availability}
The empirical section of this paper employs seven Italian macroeconomic time series, produced by the OECD, which are publicly available and downloadable from the FRED website (\url{https://fred.stlouisfed.org}). The dataset used in the analysis is also provided as an ancillary file of this arXiv submission.

\noindent\textbf{Code availability}
The R code used to produce the results of this paper is available as ancillary files of this arXiv submission.

\vspace{2cm}
\appendix

\section{Additional Simulation Results}\label{appendix:percentage_results}

Percentage differences are reported only for the first four simulation scenarios, where the VAR model provides a common benchmark. In the heteroskedastic scenario, the benchmark is a GARCH model targeting conditional variance, making relative percentage comparisons less informative. 

\begin{table*}[!ht]
\centering
\caption{Average percentage difference in MSE compared to the VAR benchmark model across the first four scenarios.}
\label{tab:appendix_mse_percentage}
\begin{tabular}{lccccc}
\toprule
\textbf{Model}
& \textbf{Stationary} 
& \textbf{Seasonal} 
& \textbf{Outliers} 
& \textbf{VAR(4)} \\
\midrule
VAR            &   0.00\% &   0.00\% &   0.00\% &    0.00\%  \\
LSTM           &  +4.90\% &  +2.58\% &  +4.60\% &   -4.03\%  \\
Random Forest  &  +6.52\% &  +5.25\% &  +6.76\% &   +6.77\%  \\
Bagging        &  +8.95\% &  +8.99\% &  +8.95\% &  +14.48\%  \\
XGBoost        &  +5.12\% & +12.46\% & +11.10\% &  +13.81\%  \\
LightGBM       &  +3.45\% &  +9.64\% & +21.78\% &  +12.60\%  \\
CatBoost       &  +8.12\% & +36.29\% & +17.71\% &  +51.22\%  \\
SVM Linear     &  +3.78\% &  +1.01\% &  +4.44\% &   +5.15\%  \\
SVM Radial     & +13.47\% &  +5.69\% &  +6.13\% &  +13.58\%  \\
SVM Polynomial &  +6.70\% &  +2.42\% &  +5.47\% &   +6.73\%  \\
\botrule
\end{tabular}
\end{table*}

\begin{table*}[!ht]
\centering
\caption{Average percentage difference in SMAPE compared to the VAR benchmark model across the first four scenarios.}
\label{tab:appendix_smape_percentage}
\begin{tabular}{lccccc}
\toprule
\textbf{Model}
& \textbf{Stationary} 
& \textbf{Seasonal} 
& \textbf{Outliers} 
& \textbf{VAR(4)} 
\\
\midrule
VAR            &   0.00\% &   0.00\% &   0.00\% &   0.00\% \\
LSTM           &  +1.18\% &  +1.26\% &  +2.19\% &  -1.54\% \\
Random Forest  &  +2.59\% &  +2.11\% &  +2.85\% &  +3.05\% \\
Bagging        &  +3.74\% &  +3.64\% &  +4.09\% &  +6.37\% \\
XGBoost        &  +1.97\% &  +5.24\% &  +4.71\% &  +6.34\% \\
LightGBM       &  +1.32\% &  +3.59\% &  +9.88\% &  +5.86\% \\
CatBoost       &  +3.98\% & +15.05\% &  +9.42\% & +17.31\% \\
SVM Linear     &  +1.96\% &  +0.47\% &  -0.40\% &  +2.31\% \\
SVM Radial     &  +5.54\% &  +2.45\% &  +0.53\% &  +5.76\% \\
SVM Polynomial & +16.06\% &  +0.94\% &  +0.11\% &  +9.61\% \\
\botrule
\end{tabular}
\end{table*}

\FloatBarrier
\vspace{3cm}

\bibliography{sn-bibliography}  


\begin{thebibliography}{32}
\ifx \bisbn   \undefined \def \bisbn  #1{ISBN #1}\fi
\ifx \binits  \undefined \def \binits#1{#1}\fi
\ifx \bauthor  \undefined \def \bauthor#1{#1}\fi
\ifx \batitle  \undefined \def \batitle#1{#1}\fi
\ifx \bjtitle  \undefined \def \bjtitle#1{#1}\fi
\ifx \bvolume  \undefined \def \bvolume#1{\textbf{#1}}\fi
\ifx \byear  \undefined \def \byear#1{#1}\fi
\ifx \bissue  \undefined \def \bissue#1{#1}\fi
\ifx \bfpage  \undefined \def \bfpage#1{#1}\fi
\ifx \blpage  \undefined \def \blpage #1{#1}\fi
\ifx \burl  \undefined \def \burl#1{\textsf{#1}}\fi
\ifx \doiurl  \undefined \def \doiurl#1{\url{https://doi.org/#1}}\fi
\ifx \betal  \undefined \def \betal{\textit{et al.}}\fi
\ifx \binstitute  \undefined \def \binstitute#1{#1}\fi
\ifx \binstitutionaled  \undefined \def \binstitutionaled#1{#1}\fi
\ifx \bctitle  \undefined \def \bctitle#1{#1}\fi
\ifx \beditor  \undefined \def \beditor#1{#1}\fi
\ifx \bpublisher  \undefined \def \bpublisher#1{#1}\fi
\ifx \bbtitle  \undefined \def \bbtitle#1{#1}\fi
\ifx \bedition  \undefined \def \bedition#1{#1}\fi
\ifx \bseriesno  \undefined \def \bseriesno#1{#1}\fi
\ifx \blocation  \undefined \def \blocation#1{#1}\fi
\ifx \bsertitle  \undefined \def \bsertitle#1{#1}\fi
\ifx \bsnm \undefined \def \bsnm#1{#1}\fi
\ifx \bsuffix \undefined \def \bsuffix#1{#1}\fi
\ifx \bparticle \undefined \def \bparticle#1{#1}\fi
\ifx \barticle \undefined \def \barticle#1{#1}\fi
\bibcommenthead
\ifx \bconfdate \undefined \def \bconfdate #1{#1}\fi
\ifx \botherref \undefined \def \botherref #1{#1}\fi
\ifx \url \undefined \def \url#1{\textsf{#1}}\fi
\ifx \bchapter \undefined \def \bchapter#1{#1}\fi
\ifx \bbook \undefined \def \bbook#1{#1}\fi
\ifx \bcomment \undefined \def \bcomment#1{#1}\fi
\ifx \oauthor \undefined \def \oauthor#1{#1}\fi
\ifx \citeauthoryear \undefined \def \citeauthoryear#1{#1}\fi
\ifx \endbibitem  \undefined \def \endbibitem {}\fi
\ifx \bconflocation  \undefined \def \bconflocation#1{#1}\fi
\ifx \arxivurl  \undefined \def \arxivurl#1{\textsf{#1}}\fi
\csname PreBibitemsHook\endcsname

\bibitem[\protect\citeauthoryear{Ahmed et~al.}{2010}]{ahmed2010}
\begin{barticle}
\bauthor{\bsnm{Ahmed}, \binits{N.}},
\bauthor{\bsnm{Atiya}, \binits{A.}},
\bauthor{\bsnm{El~Gayar}, \binits{N.}},
\bauthor{\bsnm{El-Shishiny}, \binits{H.}}:
\batitle{An empirical comparison of machine learning models for time series
  forecasting}.
\bjtitle{Econometric Reviews}
\bvolume{29}(\bissue{5--6}),
\bfpage{594}--\blpage{621}
(\byear{2010})
\doiurl{10.1080/07474938.2010.481556}
\end{barticle}
\endbibitem

\bibitem[\protect\citeauthoryear{Barysheva}{2023}]{Barysheva2023}
\begin{botherref}
\oauthor{\bsnm{Barysheva}, \binits{A.}}:
Time Series Forecasting Using Gradient Boosting Algorithms.
Technical Report
(2023).
\url{https://libeldoc.bsuir.by/bitstream/123456789/54369/1/Barysheva_Time.pdf}
\end{botherref}
\endbibitem

\bibitem[\protect\citeauthoryear{Bontempi et~al.}{2013}]{bontempi2013}
\begin{botherref}
\oauthor{\bsnm{Bontempi}, \binits{G.}},
\oauthor{\bsnm{Ben~Taieb}, \binits{S.}},
\oauthor{\bsnm{Le~Borgne}, \binits{Y.-A.}}:
Machine Learning Strategies for Time Series Forecasting.
Springer
(2013).
\doiurl{10.1007/978-3-642-36318-4_5}
\end{botherref}
\endbibitem

\bibitem[\protect\citeauthoryear{Bollerslev}{1986}]{bollerslev1986}
\begin{barticle}
\bauthor{\bsnm{Bollerslev}, \binits{T.}}:
\batitle{Generalized autoregressive conditional heteroskedasticity}.
\bjtitle{Journal of Econometrics}
\bvolume{31}(\bissue{3}),
\bfpage{307}--\blpage{327}
(\byear{1986})
\end{barticle}
\endbibitem

\bibitem[\protect\citeauthoryear{Breiman}{1996}]{Breiman1996}
\begin{barticle}
\bauthor{\bsnm{Breiman}, \binits{L.}}:
\batitle{Bagging predictors}.
\bjtitle{Machine Learning}
\bvolume{24}(\bissue{2}),
\bfpage{123}--\blpage{140}
(\byear{1996})
\end{barticle}
\endbibitem

\bibitem[\protect\citeauthoryear{Breiman}{2001}]{Breiman2001}
\begin{barticle}
\bauthor{\bsnm{Breiman}, \binits{L.}}:
\batitle{Random forests}.
\bjtitle{Machine Learning}
\bvolume{45}(\bissue{1}),
\bfpage{5}--\blpage{32}
(\byear{2001})
\end{barticle}
\endbibitem

\bibitem[\protect\citeauthoryear{Chen and Guestrin}{2016}]{Chen2016}
\begin{bchapter}
\bauthor{\bsnm{Chen}, \binits{T.}},
\bauthor{\bsnm{Guestrin}, \binits{C.}}:
\bctitle{Xgboost: A scalable tree boosting system}.
In: \bbtitle{Proceedings of the 22nd ACM SIGKDD International Conference on
  Knowledge Discovery and Data Mining},
pp. \bfpage{785}--\blpage{794}
(\byear{2016})
\end{bchapter}
\endbibitem

\bibitem[\protect\citeauthoryear{Dorogush et~al.}{2018}]{Dorogush2018}
\begin{botherref}
\oauthor{\bsnm{Dorogush}, \binits{A.V.}},
\oauthor{\bsnm{Ershov}, \binits{V.}},
\oauthor{\bsnm{Gulin}, \binits{A.}}:
CatBoost: Gradient Boosting with Categorical Features Support
(2018)
\end{botherref}
\endbibitem

\bibitem[\protect\citeauthoryear{Engle}{1982}]{engle1982}
\begin{barticle}
\bauthor{\bsnm{Engle}, \binits{R.F.}}:
\batitle{Autoregressive conditional heteroscedasticity with estimates of the
  variance of united kingdom inflation}.
\bjtitle{Econometrica}
\bvolume{50}(\bissue{4}),
\bfpage{987}--\blpage{1007}
(\byear{1982})
\end{barticle}
\endbibitem

\bibitem[\protect\citeauthoryear{FRED}{2024}]{fred2024}
\begin{botherref}
\oauthor{\bsnm{FRED}}:
Federal Reserve Economic Data, OECD Macroeconomic Time Series.
\url{https://fred.stlouisfed.org/}.
Accessed: 2024
(2024)
\end{botherref}
\endbibitem

\bibitem[\protect\citeauthoryear{Friedman}{2001}]{Friedman2001}
\begin{barticle}
\bauthor{\bsnm{Friedman}, \binits{J.H.}}:
\batitle{Greedy function approximation: A gradient boosting machine}.
\bjtitle{Annals of Statistics}
\bvolume{29}(\bissue{5}),
\bfpage{1189}--\blpage{1232}
(\byear{2001})
\end{barticle}
\endbibitem

\bibitem[\protect\citeauthoryear{Feng et~al.}{2017}]{Feng2017}
\begin{barticle}
\bauthor{\bsnm{Feng}, \binits{G.}},
\bauthor{\bsnm{Wang}, \binits{J.}},
\bauthor{\bsnm{Li}, \binits{K.}}:
\batitle{Deep learning for predicting volatility}.
\bjtitle{Decision Support Systems}
\bvolume{95},
\bfpage{1}--\blpage{11}
(\byear{2017})
\end{barticle}
\endbibitem

\bibitem[\protect\citeauthoryear{Francq and Zakoian}{2019}]{francq2019}
\begin{bbook}
\bauthor{\bsnm{Francq}, \binits{C.}},
\bauthor{\bsnm{Zakoian}, \binits{J.-M.}}:
\bbtitle{GARCH Models: Structure, Statistical Inference and Financial
  Applications},
\bedition{2nd} edn.
\bpublisher{Wiley},
\blocation{Hoboken, NJ}
(\byear{2019})
\end{bbook}
\endbibitem

\bibitem[\protect\citeauthoryear{Gu et~al.}{2020}]{Gu2020}
\begin{barticle}
\bauthor{\bsnm{Gu}, \binits{S.}},
\bauthor{\bsnm{Kelly}, \binits{B.}},
\bauthor{\bsnm{Xiu}, \binits{D.}}:
\batitle{Empirical asset pricing via machine learning}.
\bjtitle{Review of Financial Studies}
\bvolume{33}(\bissue{5}),
\bfpage{2223}--\blpage{2273}
(\byear{2020})
\end{barticle}
\endbibitem

\bibitem[\protect\citeauthoryear{Hewamalage et~al.}{2021}]{hewamalage2021}
\begin{barticle}
\bauthor{\bsnm{Hewamalage}, \binits{H.}},
\bauthor{\bsnm{Bergmeir}, \binits{C.}},
\bauthor{\bsnm{Bandara}, \binits{K.}}:
\batitle{Recurrent neural networks for time series forecasting: Current status
  and future directions}.
\bjtitle{International Journal of Forecasting}
\bvolume{37}(\bissue{1}),
\bfpage{388}--\blpage{427}
(\byear{2021})
\doiurl{10.1016/j.ijforecast.2020.06.008}
\end{barticle}
\endbibitem

\bibitem[\protect\citeauthoryear{Hartanto et~al.}{2023}]{Hartanto2023}
\begin{barticle}
\bauthor{\bsnm{Hartanto}, \binits{A.D.}},
\bauthor{\bsnm{Kholik}, \binits{Y.N.}},
\bauthor{\bsnm{Pristyanto}, \binits{Y.}}:
\batitle{Stock price time series data forecasting using the light gradient
  boosting machine (lightgbm) model}.
\bjtitle{JOIV: International Journal on Informatics Visualization}
\bvolume{7}(\bissue{3}),
\bfpage{654}--\blpage{661}
(\byear{2023})
\end{barticle}
\endbibitem

\bibitem[\protect\citeauthoryear{Hochreiter and
  Schmidhuber}{1997}]{Hochreiter1997}
\begin{barticle}
\bauthor{\bsnm{Hochreiter}, \binits{S.}},
\bauthor{\bsnm{Schmidhuber}, \binits{J.}}:
\batitle{Long short-term memory}.
\bjtitle{Neural Computation}
\bvolume{9}(\bissue{8}),
\bfpage{1735}--\blpage{1780}
(\byear{1997})
\end{barticle}
\endbibitem

\bibitem[\protect\citeauthoryear{Hua et~al.}{2019}]{Hua2019}
\begin{botherref}
\oauthor{\bsnm{Hua}, \binits{X.}},
\oauthor{\bsnm{Zhang}, \binits{H.}},
\oauthor{\bsnm{Chen}, \binits{K.}},
\oauthor{\bsnm{Liu}, \binits{S.}}:
Deep learning with lstm for financial time series forecasting,
93--97
(2019)
\end{botherref}
\endbibitem

\bibitem[\protect\citeauthoryear{Islam et~al.}{2022}]{Islam2022}
\begin{botherref}
\oauthor{\bsnm{Islam}, \binits{S.M.N.}},
\oauthor{\bsnm{Thakur}, \binits{N.}},
\oauthor{\bsnm{Garg}, \binits{K.}},
\oauthor{\bsnm{Gupta}, \binits{A.}}:
A Recent Survey on LSTM Techniques for Time-Series Data Forecasting: Present
  State and Future Directions.
CRC Press
(2022)
\end{botherref}
\endbibitem

\bibitem[\protect\citeauthoryear{Jin et~al.}{2013}]{Jin2013}
\begin{barticle}
\bauthor{\bsnm{Jin}, \binits{S.}},
\bauthor{\bsnm{Su}, \binits{L.}},
\bauthor{\bsnm{Ullah}, \binits{A.}}:
\batitle{Robustify financial time series forecasting with bagging}.
\bjtitle{Econometric Reviews}
\bvolume{33}(\bissue{5--6}),
\bfpage{575}--\blpage{605}
(\byear{2013})
\doiurl{10.1080/07474938.2013.825142}
\end{barticle}
\endbibitem

\bibitem[\protect\citeauthoryear{Kingma and Ba}{2015}]{Kingma2015}
\begin{botherref}
\oauthor{\bsnm{Kingma}, \binits{D.P.}},
\oauthor{\bsnm{Ba}, \binits{J.}}:
Adam: A method for stochastic optimization.
International Conference on Learning Representations
(2015)
\end{botherref}
\endbibitem

\bibitem[\protect\citeauthoryear{Ke et~al.}{2017}]{Ke2017}
\begin{bchapter}
\bauthor{\bsnm{Ke}, \binits{G.}},
\bauthor{\bsnm{Meng}, \binits{Q.}},
\bauthor{\bsnm{Finley}, \binits{T.}},
\bauthor{\bsnm{Wang}, \binits{T.}},
\bauthor{\bsnm{Chen}, \binits{W.}},
\bauthor{\bsnm{Ma}, \binits{W.}},
\bauthor{\bsnm{Ye}, \binits{Q.}},
\bauthor{\bsnm{Liu}, \binits{T.-Y.}}:
\bctitle{Lightgbm: A highly efficient gradient boosting decision tree}.
In: \bbtitle{Advances in Neural Information Processing Systems}
(\byear{2017})
\end{bchapter}
\endbibitem

\bibitem[\protect\citeauthoryear{Kader et~al.}{2022}]{Kader2022}
\begin{botherref}
\oauthor{\bsnm{Kader}, \binits{N.I.A.}},
\oauthor{\bsnm{Yusof}, \binits{U.K.}},
\oauthor{\bsnm{Khalid}, \binits{M.N.A.}}:
A review of long short-term memory approach for time series analysis and
  forecasting,
12--21
(2022)
\doiurl{10.1007/978-3-031-20429-6_2}
\end{botherref}
\endbibitem

\bibitem[\protect\citeauthoryear{Lim and Zohren}{2021}]{Lim2021}
\begin{barticle}
\bauthor{\bsnm{Lim}, \binits{B.}},
\bauthor{\bsnm{Zohren}, \binits{S.}}:
\batitle{Time-series forecasting with deep learning: a survey}.
\bjtitle{Philosophical Transactions of the Royal Society A}
\bvolume{379}(\bissue{2194}),
\bfpage{20200209}
(\byear{2021})
\doiurl{10.1098/rsta.2020.0209}
\end{barticle}
\endbibitem

\bibitem[\protect\citeauthoryear{Makridakis}{1993}]{Makridakis1993}
\begin{barticle}
\bauthor{\bsnm{Makridakis}, \binits{S.}}:
\batitle{Accuracy measures: Theoretical and practical concerns}.
\bjtitle{International Journal of Forecasting}
\bvolume{9}(\bissue{4}),
\bfpage{527}--\blpage{529}
(\byear{1993})
\doiurl{10.1016/0169-2070(93)90079-3}
\end{barticle}
\endbibitem

\bibitem[\protect\citeauthoryear{Marzak et~al.}{2025}]{Marzak2025}
\begin{bchapter}
\bauthor{\bsnm{Marzak}, \binits{Z.}},
\bauthor{\bsnm{Benabbou}, \binits{R.}},
\bauthor{\bsnm{Mouatassim}, \binits{S.}},
\bauthor{\bsnm{Benhra}, \binits{J.}}:
\bctitle{Forecasting multivariate time series with trend and seasonality: A
  random forest approach}.
In: \beditor{\bsnm{Dassisti}, \binits{M.}},
\beditor{\bsnm{Madani}, \binits{K.}},
\beditor{\bsnm{Panetto}, \binits{H.}} (eds.)
\bbtitle{Innovative Intelligent Industrial Production and Logistics. IN4PL
  2024}.
\bsertitle{Communications in Computer and Information Science},
vol. \bseriesno{2373},
pp. \bfpage{128}--\blpage{144}.
\bpublisher{Springer},
\blocation{Cham}
(\byear{2025}).
\doiurl{10.1007/978-3-031-80775-6_9}
\end{bchapter}
\endbibitem

\bibitem[\protect\citeauthoryear{Sims}{1980}]{Sims1980}
\begin{barticle}
\bauthor{\bsnm{Sims}, \binits{C.A.}}:
\batitle{Macroeconomics and reality}.
\bjtitle{Econometrica}
\bvolume{48}(\bissue{1}),
\bfpage{1}--\blpage{48}
(\byear{1980})
\end{barticle}
\endbibitem

\bibitem[\protect\citeauthoryear{Smola and Sch{\"o}lkopf}{2004}]{Smola2004}
\begin{barticle}
\bauthor{\bsnm{Smola}, \binits{A.J.}},
\bauthor{\bsnm{Sch{\"o}lkopf}, \binits{B.}}:
\batitle{A tutorial on support vector regression}.
\bjtitle{Statistics and Computing}
\bvolume{14}(\bissue{3}),
\bfpage{199}--\blpage{222}
(\byear{2004})
\end{barticle}
\endbibitem

\bibitem[\protect\citeauthoryear{Sapankevych and
  Sankar}{2009}]{Sapankevych2009}
\begin{barticle}
\bauthor{\bsnm{Sapankevych}, \binits{N.I.}},
\bauthor{\bsnm{Sankar}, \binits{R.}}:
\batitle{Time series prediction using support vector machines: A survey}.
\bjtitle{IEEE Computational Intelligence Magazine}
\bvolume{4}(\bissue{2}),
\bfpage{24}--\blpage{38}
(\byear{2009})
\doiurl{10.1109/MCI.2009.932254}
\end{barticle}
\endbibitem

\bibitem[\protect\citeauthoryear{Vapnik}{1995}]{Vapnik1995}
\begin{bbook}
\bauthor{\bsnm{Vapnik}, \binits{V.N.}}:
\bbtitle{The Nature of Statistical Learning Theory}.
\bpublisher{Springer},
\blocation{New York}
(\byear{1995})
\end{bbook}
\endbibitem

\bibitem[\protect\citeauthoryear{Wang et~al.}{2023}]{Wang2023}
\begin{barticle}
\bauthor{\bsnm{Wang}, \binits{J.}},
\bauthor{\bsnm{Cheng}, \binits{Q.}},
\bauthor{\bsnm{Dong}, \binits{Y.}}:
\batitle{An xgboost-based multivariate deep learning framework for stock index
  futures price forecasting}.
\bjtitle{Kybernetes}
\bvolume{52}(\bissue{10}),
\bfpage{4158}--\blpage{4177}
(\byear{2023})
\doiurl{10.1108/K-12-2021-1289}
\end{barticle}
\endbibitem

\bibitem[\protect\citeauthoryear{Zivot and Wang}{2003}]{zivot2003}
\begin{bchapter}
\bauthor{\bsnm{Zivot}, \binits{E.}},
\bauthor{\bsnm{Wang}, \binits{J.}}:
\bctitle{Vector autoregressive models for multivariate time series}.
In: \bbtitle{Modeling Financial Time Series with S-PLUS},
pp. \bfpage{385}--\blpage{429}.
\bpublisher{Springer},
\blocation{New York, NY}
(\byear{2003}).
\doiurl{10.1007/978-0-387-21763-5_11}
\end{bchapter}
\endbibitem

\end{thebibliography}

\end{document}